# Compositional RTL Verification with Theorem Proving and Model Checking

Yu Zeng
Amazon, New York, NY, USA
yzarg@amazon.com

Todd Swanson
Amazon, Austin, TX, USA
todswans@amazon.com

**Abstract — LLMs now write SystemVerilog Assertions (SVAs) quickly and in large numbers, which makes an old sign-off question harder: are the assertions complete? Teams answer it only indirectly, with formal coverage, mutation scores and bug hunts. We present AssertALL, a flow in which an LLM agent does the heavy work and a theorem prover keeps it honest, so that completeness is proved rather than argued. The agent writes, in Lean, a functional specification of the block, a design-faithful model that follows the RTL, and a proof that the model meets the specification. A design-independent generator turns the proved model into per-clock SVAs, which a commercial model checker proves on the RTL. A machine-checked bridge theorem states that if every generated SVA holds, the RTL's port behaviour is allowed by the specification, so the many small model-checking results compose into one block-level guarantee. We applied the flow to a 14-module data-routing block of a production tensor engine, using Claude Code with Claude Opus 5.5; one engineer reviewed only the specification and the signal map. Measured with standard sign-off metrics against the block's mature hand-written suite (482 assertions), the generated suite (182 assertions) puts 65% of the functional registers into its formal core (hand-written: 53%). It detects 92% of functional mutation faults (89%). It catches every historical RTL bug in our experiments except one. The work also uncovered new specification, testbench and RTL issues.**

## I. Introduction

Formal property verification (FPV) is now a sign-off tool for many blocks. A long-standing problem in formal sign-off is completeness: the tool proves only what was written down, so every review starts with the same question, are the assertions enough? The answers the industry uses are indirect: cone-of-influence (COI) and formal-core coverage [1], [2], arguments about bounded-proof depth [3], and mutation or "break the testbench" exercises [4]. They all measure a property set after it has been written. None of them can show that it is complete.

Large language models make this question more pressing. LLMs are now used to draft verification plans, environments and SVAs [5], [6], [7]. They write assertions much faster than engineers can review them, so reviewing every assertion by hand becomes very time-consuming. More assertions, written faster and understood less, make "are they complete?" harder to answer, not easier.

We answer it with a proof, and we use the LLM to produce that proof, in a flow we call **AssertALL**. An LLM agent writes a functional specification of the block, a design-faithful model that follows the RTL, and a proof in the Lean theorem prover that the model meets the specification. Lean's kernel checks every step, so an agent's mistake can make a proof fail but cannot make a false proof pass: **the theorem prover is the LLM's safety rope.** SVAs are then generated mechanically from the proved model, and a commercial model checker proves them on the shipping RTL. A bridge theorem, also proved in Lean, states that if every generated SVA holds, the RTL's port behaviour is allowed by the specification, so the generated set is complete by construction. The engineer reviews only the two inputs the proofs cannot check: the specification, which must say what the designers intend, and the signal map that ties the model to RTL signals. The design-faithful model, the proofs and the SVAs need no human review.

The flow has another strength. Asking an LLM to write a rigorous specification in Lean from the design documents is itself an effective way to find errors in those documents. A machine-checked specification cannot leave a case vague or let two statements contradict each other, so gaps and contradictions in the documents come out as concrete questions. In our case study, most of the new issues we found, in the RTL, in the ISA document and in the existing testbench, came out this way, before any model checking.

The rest of the paper is organised as follows. Section II gives background and related work. Section III describes the flow, including the safeguards we needed on the link between proof and RTL. Section IV introduces an industrial case study, and Section V evaluates the generated SVAs against the block's mature hand-written suite with the metrics a formal sign-off review already uses: formal core, mutation analysis with VC Formal's Formal Testbench Analyzer (FTA), and the replay of 24 real bugs fixed over ten months. Section V also lists these new issues. Section VI gives limitations, and Section VII concludes.

## II. Background and Related Work

**Formal coverage in sign-off.** Three measurements are standard [1], [2]. COI coverage counts the logic structurally connected to some assertion; it is known to be optimistic. The formal core (or proof core) is the part of the COI that the engine actually needed to complete the proofs, so logic outside it could be broken without any assertion noticing. Mutation analysis injects small faults into the RTL and counts how many make an assertion fail. Undetected faults point at holes, but they also include equivalent mutants and faults beyond a bounded proof.

**Model checking and theorem proving.** A model checker works directly on the shipping RTL and needs no manual proof, but its capacity limits how much of a block one property can cover. A theorem prover can reason about a whole block, over unbounded time and for every configuration, but to reason about the shipping RTL it needs the RTL translated into its own language [10], and proofs about a large translated design take much effort. Related work includes end-to-end property generation from machine-readable ISA specifications [8], compositional verification with formal component and interface specifications [9], automatic translation of RTL into a theorem prover [10], and lightweight theorem proving inside model checkers to help hard proofs converge [11]. Our flow combines the two in a fundamentally different way: each method covers what the other cannot. The theorem prover proves that the model checker's assertions are complete with respect to the specification: if they all hold, the RTL meets the specification. No model checker can answer this about its own property set. The model checker proves each assertion on the shipping RTL, where it only has to reason about localized hardware behaviour, one clock and one register or output at a time.

## III. The AssertALL Flow

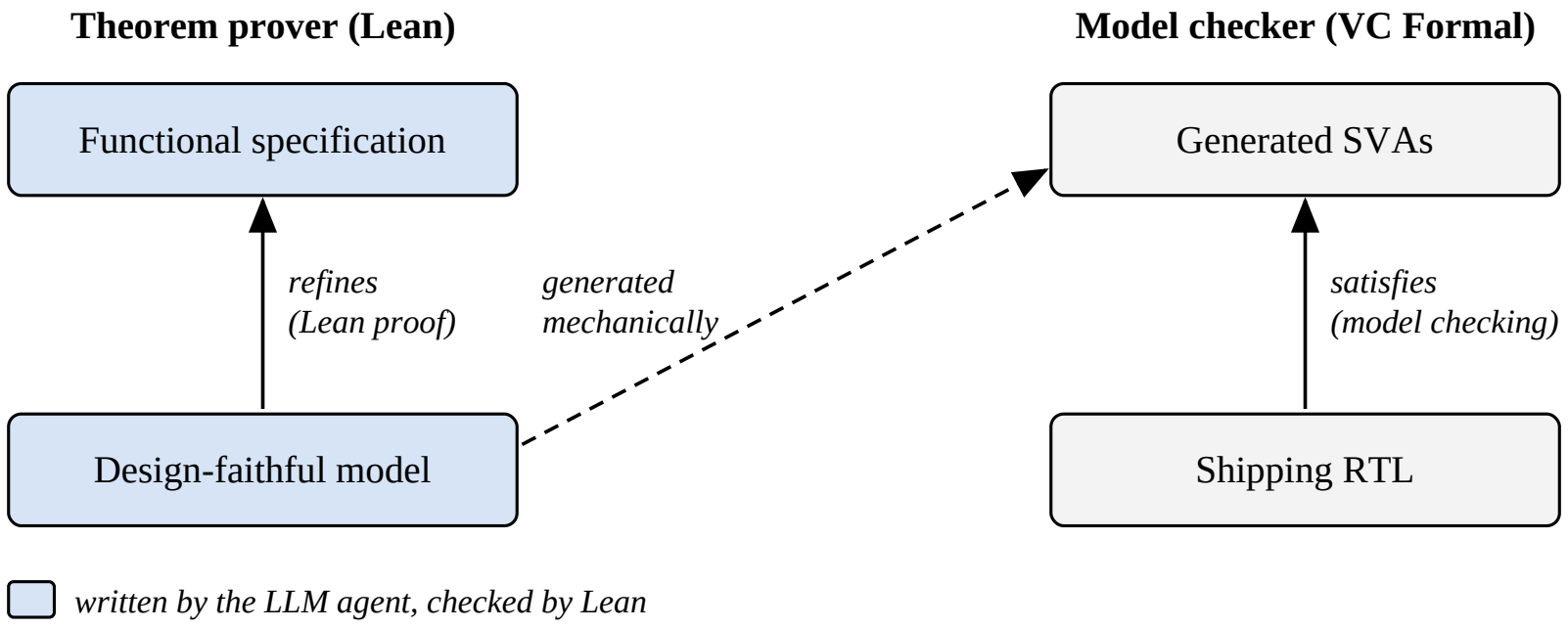

Fig. 1. The AssertALL flow. Shaded boxes are written by the LLM agent and checked by Lean; the SVAs are generated from the model mechanically. Solid arrows read "the lower box meets the upper one", by a Lean proof (left) or by model checking (right).

### *A. Functional specification*

The specification is a pure function. Given the input history on every port, it returns the output histories the block is allowed to produce. It has no clock, no FIFOs and no timing. For a FIFO, for example, the specification is just a list, with functions that append to it and remove from it.

The specification covers every instruction type the block handles. Inputs that break the documented interface rules get "no promise", meaning any output is allowed. So the legality rules are part of the specification and can be reviewed on their own.

The specification is built from one function per processing stage. A sub-unit that was verified earlier with the same flow is not re-proven: the block's specification calls that sub-unit's specification as a function.

In practice, the LLM agent writes the specification by reading the design documents and the ISA. Where the documents are silent, it falls back on the RTL and records the case as a question for the designers. The engineer then reviews the specification against the documents.

## *B. Design-faithful model and refinement*

The design-faithful model follows the RTL closely: it has one module per RTL submodule, and its state names are the RTL register names. Its behaviour is a set of actions, each matching a hardware event such as a push into a FIFO. An action has:

- a condition under which it can happen;
- the state it updates;
- the output it produces.

We then prove in Lean that the design-faithful model **refines** the specification. Refinement means that every sequence of port events the model can produce, under any input timing and any back-pressure, is one the specification allows: whatever the model does at its ports is correct. This proof, written by the LLM agent, is where most of the effort lies, because it relates clocked, stateful behaviour to a function with no clock. Lean's kernel checks every step, and the proof uses only Lean's standard axioms, with no unproved steps.

## *C. From the model to SVAs*

The generator works from the proved model, not from the RTL, so a check expresses what the proved model says the RTL must do. Fig. 2 shows this for the FIFO above. The model's `step` function gives the next count, so the generated check says the RTL's next count must equal it. The model's `init` gives the count after reset, so a second check compares the RTL's value there.

```
-- (a) design-faithful model of a FIFO counter, in Lean (simplified)
structure St where cnt : Nat
def init : St := ⟨0⟩
def step (s : St) (push pop : Bool) : St :=
  ⟨s.cnt + (if push then 1 else 0) - (if pop then 1 else 0)⟩
```

```
// (b) generated SVAs; cnt, push, pop come from the signal map
assign cnt_next = cnt + push - pop;                              // from step
a_update: assert property (@(posedge clk) cnt == $past(cnt_next));
a_reset:  assert property (@(posedge clk) $rose(rst_n) |-> cnt == 0); // from init
```

Fig. 2. A design-faithful model of a FIFO counter (a) and the SVAs generated from it (b) (simplified; reset handling omitted).

For a real block, the generator emits such checks for every register, every output and every action. It also emits covers, which show the checks are not vacuous. The one design-specific input written by hand is a **signal map**: which RTL register holds each model state field, and which port handshake means each port event happened. Port events are defined on port wires only, never on internal nets (Section III.G).

## *D. The bridge theorem: why the checks are complete*

Each generated SVA, on its own, only says that one local property holds on the RTL. Something must still argue that, together, they leave no gap, so that passing all of them really means the RTL meets the specification. That argument is the bridge theorem. It works by induction over clocks. After reset, the RTL's state matches the model's. On each clock, if the generated SVAs hold, the RTL's next state and its outputs are exactly what the model would produce from the same state and inputs. So the RTL tracks the model clock by clock, and anything the RTL does at its ports, the model can do too.

The bridge theorem is proved in Lean, once, for any design-faithful model and signal map. It therefore applies to every SVA set our generator produces, for any design, not only to the block in our experiments. For a new design it only has to be instantiated, not proved again. It states:

> *If the RTL's state after reset matches the model's initial state, and every generated SVA holds on every clock, then every sequence of port events the RTL produces can also be produced by the design-faithful model. Because the model refines the specification, the sequence is also allowed by the specification.*

This is the compositional step. The model checker never sees an end-to-end property. Each obligation it proves concerns one clock and one register, output or action. The theorem says these local results, taken together, are enough for the block-level statement.

A script reads the list of obligations from the prover and fails if any obligation has no generated SVA. So the sign-off question "are the assertions complete?" becomes a machine check instead of a review item. Obligations and SVAs are not one to one. An obligation about a large structure, such as a FIFO, is checked by several smaller SVAs, one per entry, which are easier for the model checker. An obligation about logic that is tied to constants in a configuration needs no SVA. The generator also emits a few helper assertions that help the model checker prove the others. So the number of SVAs differs from the number of obligations.

### *E. Input assumptions*

The specification only makes promises for legal inputs. Whether the inputs are legal depends on the block's neighbours, the units that send it work and the units that take its outputs. What the block expects from them is captured as input assumptions, for example "a sender keeps its data stable until the block accepts it".

The LLM agent writes the input assumptions in Lean, as conditions on the block's port events. They come from the specification's legality rules and from what the design-faithful model needs from its neighbours. A Lean proof shows that whenever the input assumptions hold, the inputs are legal for the specification and meet the model's needs. SVA `assume` properties that read only the block's ports are then generated from them mechanically. The flow also generates the same rules in assert form, with bind files, so that cluster-level and chip-level simulation can check that the real neighbours obey them.

### *F. Liveness: the block never hangs*

The bridge theorem is about safety: whatever the block outputs is correct. A block that stops doing anything would satisfy it, so the flow also covers liveness: every instruction the block accepts eventually finishes. It follows the same pattern as safety. A design-independent no-hang theorem is proved once in Lean. It states that every accepted instruction eventually finishes if three things hold:

- the neighbours are fair: they eventually take what the block offers and keep sending what they started;
- on the RTL, every step that makes progress, such as pushing a result out, eventually happens whenever it stays possible;
- on the design-faithful model, the block can always take some progress step, and each such step reduces the work left.

The second condition is checked on the RTL by liveness SVAs that the generator emits from the same model, for example "if the model can push a result, the RTL eventually pushes it" (`en |-> s_eventually fired`). Where the design documents give a latency bound N, the generator can emit a bounded check instead (`en |-> ##[0:N] fired`). The fairness of the neighbours becomes assumptions on the ports. The third condition concerns the model alone, so, like the refinement proof, it is written by the LLM agent in Lean on the design-faithful model and checked by Lean's kernel. The agent picks a measure of the work left, such as the number of words still to be delivered, and proves that the model can always take a step and that every progress step reduces the measure. For the block in this paper, the generated liveness checks run on the RTL and caught a historical bug that only makes the block hang. The model-level part of the proof is still in progress.

### *G. Keeping the link honest*

A proof about the model transfers to the RTL only if the signal map, the generator and the environment are right. We added a safeguard for each way the link failed during the project (Table I).

TABLE I
Safeguards on the link between the proof and the RTL.

| Safeguard | What it catches |
| --- | --- |
| Obligation ledger | The FV status of every obligation, read from the tool's result files and tied to a fingerprint of the checker and the RTL file list. Bounded obligations become named assumptions of the theorem. |
| "Empty box" guard | An assumption or a port-event definition that reads an internal RTL signal. Both are compiled against a stand-in for the block that has only its ports. |
| Port inventory | An output port with no check, or an input port that no action reads. |
| Over-constraint check | Over-constraint. The checks are proven again with only the input assumptions, with an audit of the tool's active assumptions and a cover for each traffic type. |
| Translation validation | Generator errors. The generated SystemVerilog is compared with the prover's own evaluation on 6,000 input vectors. |

## IV. Case Study

The design under test is a data-routing block of a production tensor engine. Under instruction control it routes incoming data to several downstream units. The block has 14 RTL modules, about 190 word-level registers, 21 output ports and three configurations. It already had a mature formal testbench, written before this work: 21 checker instances with 482 assertions, reference models for its input stream, and an environment derived from the instruction-set rules. We compare this **hand-written suite** with the **generated suite** (182 assertions), which was added to the same FV configuration as extra tasks. All runs used Synopsys VC Formal with two licences and a 1-hour proof budget, unless noted.

The numbers below are for one configuration. The other two give similar results, within 3 percentage points. The historical-bug results (Section V.D) are totals over all three configurations.

## V. Results

### *A. Proof status*

With only the input assumptions, every one of the bridge theorem's 128 obligations is proven, true by construction, or bounded with no failure (Table II). No generated check fails. The bounded obligations are mostly deep FIFO entries and multi-cycle control state. They are clean to at least depth 14.

TABLE II
Status of the bridge theorem's 128 obligations.

| Proven | By construction | Bounded (named assumption) | Failed / missing |
| --- | --- | --- | --- |
| 63 | 19 | 46 | 0 |

At the level of individual SVAs, the generated suite has 180 correctness assertions (plus two performance diagnostics, not counted here). 86 of the 180 are proven and 92 are bounded with no failure. The remaining 2 are vacuous because their action cannot occur in this configuration.

For each bounded obligation, we compared the depth reached with a required depth: the first clock at which the action can occur, plus the capacity of the FIFO involved [3]. The reached depth meets it for 44 of the 46 bounded obligations. The two that fall short are the two deepest FIFOs (depth 16 reached against 17–22 required).

These numbers show what the decomposition buys. Every obligation is local, about one register, one output or one action at one clock, so the model checker never has to handle an end-to-end property of the whole block. Within a one-hour budget it proves 63 of the 109 obligations that need a proof (58%); the other 19 are trivially true because they concern logic that is unused and tied to constants in this configuration. Of the 46 bounded obligations, 44 reach the depth they need.

### *B. Coverage: no register unexplained*

Table III compares the two suites in the existing environment. Both have the same COI, covering nearly every functional register. The difference is in what the proofs actually use: the generated suite's formal core holds 65% of the functional registers, against 53% for the hand-written suite, with fewer than half as many assertions.

TABLE III
Formal core, counted in DUT registers. "Functional" means read by logic other than assertions or covers. Bounded cores are at depth 12.

| Suite | Assertions | Functional registers in formal core |
| --- | --- | --- |
| Hand-written | 482 | 53% |
| Generated | 182 | 65% |
| Both combined | — | 66% |

Combining the two suites adds only one point over the generated suite alone. The bridge theorem gives a reason for every register outside the generated suite's core, and we checked each one against that reason. They fall into three groups:

- logic read only by assertions or covers;
- the inner registers of one internal FIFO, which a separate dedicated checker covers;
- FIFO entries that a depth-12 bounded core cannot fill.

Only two registers are in the hand-written suite's core but not in the generated suite's. The generated suite does check them, but those checks stayed bounded in this run. No register is unexplained.

### *C. Mutation analysis: no unexplained miss*

VC Formal's Formal Testbench Analyzer (FTA) measures how good a property set is by breaking the design on purpose. It inserts small faults into the RTL, for example forcing a signal to a constant or inverting a condition, and uses formal proof to check, for each fault, whether some assertion that holds on the original design now fails. If one does, the fault is *detected*. If every assertion still holds, the fault is *not detected*, which points either at a hole in the property set or at a fault that cannot change behaviour. Because the check is a formal proof rather than a simulation, a detection does not depend on test stimulus. FTA generates 2,640 RTL and connectivity faults for the block's 14 modules. We leave out the 497 that fall in the RTL's own assertion and cover code, which never drives an output, and ran each suite, and both combined, on the remaining 2,143 faults in the same environment (Table IV).

TABLE IV
FTA detection, of 2,143 faults.

| Suite | Detected |
| --- | --- |
| Hand-written | 89.3% |
| Generated | 91.8% |
| Both combined | 91.9% |

- Faults only the generated suite detects: 56, mostly on the outputs.
- Faults only the hand-written suite detects: 3, all on one field that never reaches an output. The hand-written suite sees that field through a white-box check, so at the ports these faults are equivalent mutants.

**Explaining the misses.** The bridge theorem predicts that any fault the generated suite does not detect is one of these:

- equivalent at the ports;
- outside the model's scope, or in data the model treats as opaque;
- deeper than the bound;
- unreachable in the environment.

Of the 176 faults the generated suite does not detect:

- 108 cannot change any output, because they sit on a field that is never used, a port or padding bit that nothing reads, a parameter that folds to a constant, or a term that is always constant (equivalent mutants);
- 5 change the data on a port only while its valid signal is low, when no neighbour may read it, so the model rightly treats that data as don't-care;
- 40 are beyond the bound or unreachable in the environment.

The first two groups were sorted by inspecting where each fault sits in the source.

That leaves 23 faults the theory does not explain, and the hand-written suite does not detect them either. We re-ran all 23 ourselves, each as a separate formal run on a copy of the RTL with that one fault inserted by hand. The generated assertions caught all 23 with only the input assumptions, each within 11 clocks and 70 seconds; in the existing environment they caught 14. The other 9 change behaviour only for inputs that the existing environment never produces within the depth explored. So FTA's "not detected" overstates the real misses, for both suites, and none of these faults points to a gap in our flow. We recommend that teams who use FTA scores for sign-off re-check a sample of non-detected faults directly.

### *D. Bug replay: all but one caught*

We collected 24 bugs fixed in the block between December 2025 and October 2026, from 21 fix commits found in the repository history and the bug tracker. Each fix was reversed, or ported by hand, in a private copy of the RTL, and the generated suite ran on each mutant. A failure counts as a catch only if the same assertion does not fail on the unmodified RTL in the same environment. All of the generated suite's catches are within 15 clocks; the slowest took 43 minutes.

The generated SVAs catch every historical bug in our experiments except one. That bug needs two back-to-back loads with different parameters, which is deeper than the bound the runs reached. It leaves only an indirect sign: six assertions that are proven on the correct RTL can no longer be proven on the buggy one.

### *E. New issues found*

The bug replay shows what the flow would have caught. The following issues are new: the flow found them during this work, most of them while writing the specification, before any model checking.

1. **A counter overflow that can hang the block on large inputs.** The block's own assertion on that counter does not fire.
2. **A contradiction in the ISA document.** Different parts of the document disagree on the order in which some data arrives.
3. **A defect in the existing testbench's input model.** It caused false failures and hid legal traffic behind compensating assumptions.
4. **Over-constraint in the existing environment.** Some assumptions constrained internal signals, and some rules rejected inputs that the ISA allows.
5. **A bug in a sub-unit on an earlier RTL release**, found when the same flow was applied to that sub-unit.

These findings show **another strength** of the flow. Asking an LLM to write a rigorous specification in Lean from the design documents is itself an effective way to find errors in those documents. A machine-checked specification cannot leave a case vague or let two statements contradict each other, so the gaps and contradictions in the documents come out as concrete questions, most of them before any model checking starts.

### *F. Effort and the role of the LLM*

The agent was Claude Code running Claude Opus 5.5. It wrote the specification, the design-faithful model, the refinement and bridge proofs, the generator, the safeguards and the experiment scripts. The engineer reviewed only the specification and the signal map, the two inputs the proofs cannot check. Most of that review was answering questions about intended behaviour that writing the specification raised (Section V.E); several of these needed the designers. The design-faithful model, the proofs and the generated SVAs were not reviewed by hand. They do not need to be, because the Lean kernel checks every proof and the model checker checks every SVA on the RTL. The agent did make mistakes, and they surfaced as failed proofs or failed checks. An independent audit of the RTL link, also run by the agent, found the weak points that led to the safeguards in Table I. In our first development of this block, writing the specification and the design-faithful model took the agent about 3 hours of working time, and writing the refinement proof about 8 hours, all within about 30 hours of calendar time. No proof step was written by hand.

## VI. Limitations

- **Bounded results.** Many generated checks are bounded. In the existing environment, the generated suite proves 75 of its 182 assertions, against 339 of 482 for the hand-written suite. Where proofs did not converge, the coverage numbers use bounded cores.

- **Trusted parts.** The guarantee rests on:
  - the specification, which in six places has no source independent of the RTL;
  - the signal map;
  - the generator, which is validated but not proved;
  - the model checker.
- **Input assumptions.** The block-level runs assume them; only cluster-level simulation checks them.
- **Reset.** Our runs apply reset once, at time 0.

## VII. Conclusion

LLMs can now write assertions far faster than engineers can review them. With AssertALL, we showed that they can also write the proof that the assertions are complete, as long as a theorem prover checks that proof. Generating SVAs from a proved model turns "are the SVAs complete?" from a judgement call into a theorem with a machine-checked list of obligations. Measured with the metrics formal sign-off already uses, the generated suite for an industrial block beat the block's mature hand-written suite. It had a larger formal core with fewer than half the assertions, higher mutation detection, and it caught every real historical bug in our experiments except one (23 of 24). AssertALL is also being applied to other blocks of the same chip. Most of AssertALL is design-independent: the bridge theorem, the generator and the safeguards. A new block needs a specification, a design-faithful model and a signal map, and the LLM agent can draft all three.

## References

[1] X. Feng, X. Chen, A. Muchandikar, "Coverage Models for Formal Verification," DVCon U.S., 2017.

[2] A. Anand, C. Chen, B. N. Subramanian, "'Bounded Proof' Sign-off with Formal Coverage," DVCon U.S., 2021.

[3] N. Kim, J. Park, H. Singh, "Sign-off with Bounded Formal Verification Proofs," DVCon U.S., 2014.

[4] I. Tripathi, A. Saxena, A. Verma, "The Process and Proof for Formal Sign-off: A Live Case Study," DVCon U.S., 2016.

[5] A. Jain, K. Rawat, P. Prajapati, "GenAI Leap in Formal Verification Testplanning," DVCon India, 2024.

[6] R. C. S. Krushnan, M. J. C. Goud, S. Ramaiah, "SIGMA: Sign-off Intelligence with GenAI for Methodical Assurance in Formal Verification," DVCon U.S., 2026.

[7] M. Nie et al., "HierSVA: A Data Synthesis Pipeline, Dataset, and Benchmark for LLM-Driven Hierarchical Hardware Formal Verification," arXiv:2606.13706, 2026.

[8] A. Reid et al., "End-to-End Verification of ARM Processors with ISA-Formal," CAV 2016, LNCS 9780.

[9] Y. Xing, H. Lu, A. Gupta, S. Malik, "Compositional Verification Using a Formal Component and Interface Specification," ICCAD 2022.

[10] H. Lyu et al., "Rtl2lean: Automated RTL-to-Lean Translation with Hierarchical Theorem Generation and Lemma Reuse," arXiv: 2607.16855, 2026.

[11] E. Seligman, K. Baddam, B. L. Almeida, "Next-Generation Formal Property Verification: Lightweight Theorem Proving Integrated into Model Checking," DVCon U.S., 2024.